\documentclass[prb,
twocolumn,
superscriptaddress,showpacs,amsmath,amssymb,longbibliography]{revtex4-1}

\usepackage{xcolor}
\usepackage{graphicx}
\usepackage{hyperref}

\begin{document}

\title{v-branes -- vortex-like pre-geometric string theory}

\author{G.E.~Volovik}
\affiliation{Landau Institute for Theoretical Physics, acad. Semyonov av., 1a, 142432,
Chernogolovka, Russia}

\date{\today}

\begin{abstract}
The Akama-Diakonov-Wetterich pregeometry, the Rasetti-Regge dynamics of vortex lines in superfluids and the Hawking 4-form field strength suggest the vortex-like pre-geometric string theory in terms of the differential forms.
\end{abstract}
\pacs{
}
\maketitle 
 
 \tableofcontents
 
 \section{Introduction}

The Akama-Diakonov-Wetterich (ADW) pre-geometry theory is the route to combine the quantum gravity with quantum field theory (QFT).  Gravity emerges in terms of the gravitational tetrads $e_\mu^a$  as the bi-linear combinations of the anticommuting fermion operators.\cite{Diakonov2011,Diakonov2012,Wetterich2021,Wetterich2022,Akama1978} 
 The original action does not contain tetrads $e_\mu^a$ and metric $g_{\mu\nu}$, and thus the original ultraviolet (UV) quantum vacuum does not contain intervals, distances, directions and the relativistic Dirac particles. This action is described solely in terms of differential forms of the fermionic quantum field operators in a four-dimensional manifold, see Section \ref{ADWpregeometry}. Similar scenario takes place in condensed matter, where the bi-linear combinations of the fermionic fields produce analogue the tetrad gravity together with the "relativistic" Dirac quasi-particles.\cite{Volovik1990} 
 
 Another hint from condensed matter concerns the differential forms, see Section \ref{VortexLoops}. 
 The dynamics of quantized vortices in superfluids is governed by the Novikov-Wess-Zumino (NWZ) action.\cite{Volovik2003,RasettiRegge1975}  This dynamics looks as pre-geometric, since as distinct from the Polyakov action for fundamental strings, the action for these vortex-strings does not contain metric, being  expressed solely via the differential forms.
This suggests the possible extension of the string theory to the theory with the pre-geometric differential forms, in terms of the Novikov-Wess-Zumino and Chern-Simons actions, see Sections \ref{BranePregeometry} and \ref{ComparisonSec}.
 
This pre-geometric approach in terms of the differential forms and its application to the string theory are also supported  by the 4-form field introduced by Hawking for the description of cosmological constant. \cite{Hawking1984,Duff1989,Wu2008} In the so-called $q$-theory, the 4-form field is responsible for the nullification of the cosmological "constant" in the final equilibrium state of the Minkowski quantum vacuum.\cite{KlinkhamerVolovik2008a,KlinkhamerVolovik2008b} 
In this $q$-theory, the 4-form Chern-Simons action provides the counter-term, which compensates the $\Lambda$-term  due to thermodynamic laws without any fine-tuning, see Section \ref{HawkingLambda}.

The Triple Alliance between the Akama-Diakonov-Wetterich pre-geometry, the Rasetti-Regge vortex dynamics and the Hawking 4-form field strength in favour of the pre-geometric vortex-like brane is in the conclusion Section \ref{ConclusionSec}.

\section{Akama-Diakonov-Wetterich pregeometry}
\label{ADWpregeometry}

In the ADW pregeometry, the original UV action is expressed via the 4-forms. One of such terms in the action is the QFT analogue of the cosmological term:
\begin{equation}
S_{\rm cosm}=\frac{1}{24}e^{\alpha\beta\mu\nu} e_{abcd} \int d^4x  \, \hat E^a_\alpha   \hat E^b_\beta \hat E^c_\mu \hat E^d_\nu \,,
\label{OriginalActions}
\end{equation}
Here the 1-form operator $\hat E^a_\mu$ is:
\begin{equation}
 \hat E^a_\mu = \frac{1}{2}\left( \psi^\dagger \gamma^a\partial_\mu  \psi -  \psi^\dagger\overleftarrow{\partial_\mu}  \gamma^a\psi\right) \,,
\label{TetradsFermionsOperators}
\end{equation}
where $\gamma^a$ are four Dirac matrices.
In general the derivatives contain the spin connection 1-form  $\omega^{ab}_\mu$ (the gauge field of the Lorentz $SO(4)$ group).
There is also  the 4-form action containing the Cartan curvature 2-form $R^{ab}_{\mu\nu}$ in terms of spin connection. This term leads to the emergence of the Einstein-Hilbert-Cartan action in the infrared.\cite{Diakonov2011}

Gravity emerges in the infrared continuum limit in terms of gravitational tetrad $e^a_\mu$  -- the vacuum expectation value of the bilinear fermion 1-form $\hat E^a_\mu$:
\begin{equation}
e^a_\mu=<\hat E^a_\mu>\,.
\label{TetradsFermions}
\end{equation}
Correspondingly the metric field appears as the bilinear combination of the tetrad fields:
 \begin{equation}
g_{\mu\nu}=\eta_{ab}e^a_\mu e^b_\nu \,,
\label{DimMetric}
\end{equation}
and thus it represents the quartet of the fermionic fields.

In this scenario, the tetrad $e^a_\mu$ emerges as the order parameter of the spontaneous symmetry breaking. While the original UV action is symmetric under both coordinate transformations and spin transformations, this order parameter is invariant only under combined transformations. The similar broken symmetry mechanism takes place in the B-phase of superfluid $^3$He, where the effective gravity vielbein also emerges as bilinear combinations of the fermionic fields.\cite{Volovik1990} 

In the broken symmetry state, the original UV action  produces the action for the massless Dirac particles: 
\begin{equation}
S_{\rm Dirac}=\int d^4x\,  e\, e^\mu_a i\bar\psi  \gamma^a \nabla_\mu \psi\,,
\label{Fermions}
\end{equation}
together with the Einstein-Hilbert-Cartan action for gravity 
\begin{equation}
S_{\rm EHC}=\int d^4x\, e^{\alpha\beta\mu\nu} e_{abcd} R^{ab}_{\alpha\beta} e^c_\mu e^d_\nu\,,
\label{EHCaction}
\end{equation}
and the $\Lambda$-term coming directly from Eq.(\ref{OriginalActions}).
 
Another pre-geometry model in terms of the differential forms has been introduced by Wilczek, where instead of the bi-linear combination of the fermionic fields the gravitational vielbein $e^a_\mu \propto \nabla_\mu \phi^a$ emerges from the scalar fields  $\phi^a$. \cite{Wilczek1998,Addazi2025,Addazi2025b,Meluccio2025}  
This Wilczek pre-geometry has the condensed matter analogue represented by the elasticity tetrads $e^a_\mu = \partial_\mu X^a$,\cite{Nissinen2021} which describe the elasticity theory in crystals.\cite{Dzyaloshinskii1980}  The elasticity tetrads have been also included into the $q$-theory together with the gravitational tetrads.\cite{Klinkhamer2019}
 
 \section{Topological dynamics of vortex loops in superfluids}
 \label{VortexLoops}
 
The dynamics of the condensed matter strings -- quantized vortices in superfluids --  includes the topological action of the Novikov-Wess-Zumino (NWZ) type,\cite{RasettiRegge1975}  see also equations  (26.12) and (26.13) of the book \cite{Volovik2003}:
 \begin{equation}
S \propto n_3\int dS^{jk} e_{\mu\nu\alpha}X^\mu
 \frac{\partial X^\nu}{\partial\sigma^j} \frac{\partial X^\alpha}{\partial\sigma^k} \,.
\label{2Dsurface}
\end{equation}
Here $X^\mu(\sigma^i)$ with $\mu=1,2,3$ is the position of the element of the vortex line and $n_3$ is the 3D density of atoms.  $X^\mu(\sigma^i)$ is the function of time $t$ and of the coordinate $l$ along the vortex line, i.e. $\sigma^1 =t$ and $\sigma^2 =l$. The integral is over the surface swept by the vortex line. 

Variation of this action gives the Magnus force acting on the vortex line (per unit length). Together there are four forces acting on the vortex.\cite{Volovik2013} These are the drag Stokes force and three dissipationless transverse forces: Magnus force; Iordanskii force (analog of the gravitational Aharonov-Bohm effect); and Kopnin force (the spectral flow force, which is related to the chiral anomaly in Fermi superfluids).

Eq.(\ref{2Dsurface}) can be also expressed in terms of the integral over the 3-volume inside this 2D world-sheet:
\begin{equation}
S \propto n_3\int d^3\sigma e_{\mu\nu\alpha} e^{ijk} \frac{\partial X^\mu}{\partial\sigma^i}
 \frac{\partial X^\nu}{\partial\sigma^j} \frac{\partial X^\alpha}{\partial\sigma^k} \,.
\label{3Dvolume}
\end{equation}
This is because the integrand is the full derivative.
The action (\ref{3Dvolume}) is proportional to the number of atoms ${\cal N}=n_3V_3$ in the volume $V_3$ bounded by the area swept by the vortex loop between nucleation and annihilation,\cite{RasettiRegge1975} see also \cite{Balachandran1981,Horn2015,Penco2027}. This 3-form action also determines the vortex-instanton -- the macroscopic quantum tunneling process of vortex nucleation in moving superfluids. The probability of this process is:\cite{Volovik1972,Volovik2003} 
\begin{equation}
w \propto \exp(-2\pi {\cal N}) \,,
\label{VortexInstanton}
\end{equation} 
 where ${\cal N}$ is the number of atoms participating in this 3D instanton.
Note that such behaviour takes place only for vortex lines. For the other linear defects, such as dislocations and spin vortices such topological action is absent, and action is proportional to the area of the "world-sheet".

The NWZ term in the vortex dynamics is described in terms of the differential forms. 
Hydrodynamics in terms of the differential forms has been discussed also in Refs. \cite{Wiegmann2025a,Wiegmann2025b}.

\section{Vortex-like pre-geometric string theory}
\label{BranePregeometry}

Since the ADW pre-geometry is also described in terms of the differential forms,
it would be natural to apply the vortex experience to the construction of the corresponding pre-geometric string theory in terms of the differential forms. Vortices were considered in the 3D coordinate space, and for the relativistic case this approach is to be extended to the 4D spacetime. In this approach the action (\ref{2Dsurface}) in the dynamics of 1D vortex loops in the 3D coordinate space becomes the action for the 2D brane in the 3+1 spacetime. One obtains the following action of Novikov-Wess-Zumino type for such brane:
  \begin{equation}
S \propto T_4\int dS^{jkl} e_{\mu\nu\alpha\beta}X^\mu
 \frac{\partial X^\nu}{\partial\sigma^j} \frac{\partial X^\alpha}{\partial\sigma^k}\frac{\partial X^\beta}{\partial\sigma^l} \,.
\label{3Dsurface}
\end{equation}
Here $\mu=0,1,2,3$, and the brane is 2-dimensional. The integral is over the 3D "world-sheet" or the worldvolume -- the surface swept by this 2D brane; and $T_4$ is the corresponding "string tension" or charge, see Section \ref{ComparisonSec} below.

Note that the action for this 2D brane is essentially different from the action for the conventional 2D brane.
The difference is the same as the difference between the action for vortex lines with the NWZ term and the action for the dislocation line, which does not contain the topological term. That is why we call such a two-dimensional brane a v-brane (the vortex-like brane -- a brane possessing the properties of a vortex).
Connection of fluid dynamics and topological string theory has been also discussed in Ref.\cite{Wiegmann2025a}.

Eq.(\ref{3Dsurface}) can be expressed in terms of the integral over the 4-volume inside this 3D world-sheet:
 \begin{equation}
S \propto T_4 \int d^4\sigma e^{ijkl} e_{\mu\nu\alpha\beta}  \frac{\partial X^\mu}{\partial\sigma^i}
 \frac{\partial X^\nu}{\partial\sigma^j} \frac{\partial X^\alpha}{\partial\sigma^k}\frac{\partial X^\beta}{\partial\sigma^l} \,,
\label{4volume}
\end{equation}
since the integrand is the full derivative. 

It is important that the equations for the 1-dimensional vortex loops in Eq.(\ref{3Dvolume}) in superfluids and for the 2-dimensional v-brane in Eq.(\ref{4volume}) do not contain metric and vielbein and are expressed solely in terms of the differential forms.
These correspondingly 3-form and 4-form actions may suggest the more general string theory, where  instead of the conventional 1D strings and conventional 2D branes we have the 2D v-branes.
Possibly this has some relation to Nambu quantum mechanics.\cite{Hubsh2026,Nambu1973,Takhtajan1994}

\section{Comparison with conventional string theory}
\label{ComparisonSec}

In the string theory with the conventional 1D string loops, the Polyakov action contains metric $g^{ij}$ and also dyads $e^i_a$ for fermions:\cite{Arutyunov2009} 
 \begin{equation}
S \propto T_2\int d^2\sigma e \eta_{\mu\nu}\left( g^{ij} 
 \frac{\partial X^\mu}{\partial\sigma^i} \frac{\partial X^\nu}{\partial\sigma^j} + 2i{\bar \Psi}^\mu e^i_a \rho^a \frac{\partial \Psi^\nu}{\partial \sigma^i}
 \right)\,.
\label{StringTheory}
\end{equation}
Here $T_2$ is the string tension; $\psi^\mu$ is the fermionic field and $\rho^a$ is the 1+1 Pauli matrices.

In principle, the ADW pre-geometry can also give rise to the specific type of emergent gravity in which tetrads are absent, $e^a_\mu=<\hat E^a_\mu>=0$, while metric is present as quartet of the fermionic fields,  $g_{\mu\nu}=\eta_{ab}<\hat E^a_\mu \hat E^b_\nu> \neq 0$. This vestigial gravity with the quartet order parameter is different for fermions and for bosons.\cite{Volovik2024} In particular, the fermionic term in Eq.(\ref{StringTheory}) is absent in such gravity. It is also possible to have a phase transition between vestigial gravity and conventional gravity. The condensed matter analogue of the quartet order parameter is the charge-4e superconductor, in which the conventional BCS charge-2e superconductivity is lost due to disorder.\cite{Volovik1992}

In case of the 2D v-branes, the equations (\ref{3Dsurface}) and (\ref{4volume}) do not contain tetrads and metric. That is why they are applicable even in the pre-geometric phase.  
While the tension of the 1D string in Eq.(\ref{StringTheory}) is $T_2 \sim M^2_{\rm Planck}$, the corresponding analogue of the tension of the v-brane in Eqs.  (\ref{3Dsurface}) and (\ref{4volume}) is  $T_4 \sim M^4_{\rm Planck}$. As distinct from the tension $T_3 \sim M^3_{\rm Planck}$ of the conventional 2D brane, the "tension" $T_4$ is the 4D analogue of the density $n_3$ of atoms in superfluids in Eq.(\ref{3Dvolume}). It can be considered as the density $n_4$ of the Planck-scale "spacetime atoms" of the vacuum: 
 \begin{equation}
T_4 = n_4 \sim \frac{1}{l^4_{\rm Planck}} =M^4_{\rm Planck}\,.
\label{Tension}
\end{equation}
It can be also considered as the energy density of the quantum vacuum, see Section \ref{HawkingLambda}.

Variation of the action (\ref{3Dsurface})  gives the analog of the transverse Magnus force acting on the v-brane (per unit area). 
This also suggests the 4D analogue of the 3D vortex-instanton in Eq.(\ref{VortexInstanton}), in which ${\cal N}=n_4 V_4$ becomes the number of the "spacetime atoms" participating in the 4D instanton.

\section{v-brane and Hawking 4-form field strength}
\label{HawkingLambda}

There is the so-called $q$-theory\cite{KlinkhamerVolovik2008a,KlinkhamerVolovik2008b} that also exploits the differential form --  the 4-form field strength used by Hawking for the description of the vacuum energy.\cite{Hawking1984,Duff1989,Wu2008} The pre-geometric action  (\ref{OriginalActions}) gives rise to the vacuum energy density, $\epsilon_{\rm vac} \sim M^4_{\rm Planck}$. In the $q$-theory, this huge vacuum energy is fully 
compensated in the equilibrium ground state of the quantum vacuum, if there is no external pressure.
This compensation follows solely from thermodynamics and thus does not require the fine tuning.

The thermodynamic counterterm, which cancels the vacuum energy, comes from the action, which is linear in the Hawking 4-form field:\cite{KlinkhamerVolovik2008b}
 \begin{equation}
S_{\rm counterterm}= -\mu \int d^4x F=- \frac{\mu}{24} e^{\mu\nu\alpha\beta} \int d^4 x F_{\mu\nu\alpha\beta}\,.
\label{HawkingCounterterm}
\end{equation}
Here $F_{\alpha\beta\mu\nu}$ is the Hawking 4-form field strength, and $\mu$ is the corresponding chemical potential (Lagrange multiplier).
In the fully equilibrium Minkowski vacuum the cosmological constant is zero:  
 \begin{equation}
\Lambda_{\rm Minkowski}= \epsilon_{\rm vac} - \mu F=0\,.
\label{Compensation}
\end{equation}
This is the quantum vacuum analogue of the Gibbs-Duhem relation at zero temperature, $T=0$, and zero external pressure, $P=0$:
 \begin{equation}
\epsilon - \mu n=Ts - P=0\,,
\label{GibbsDuhem}
\end{equation}
where $s$ is the entropy density.

The present cosmological "constant" is small,\cite{KlinkhamerVolovik2008b} 
 \begin{equation}
\Lambda_{\rm present} \sim \frac{M^2_{\rm Planck}}{t^2_{\rm present}} \sim M^2_{\rm Planck}H^2\,.
\label{PresentLambda}
\end{equation}
Eventually $\Lambda$ will decay to zero when the Hubble parameter $H \rightarrow 0$, although this decay may occur quite slowly.\cite{Padmanabhan2003,Klinkhamer2016,Volovik2026} 

The counterterm in Eq.(\ref{HawkingCounterterm}) contributes to thermodynamics and cancels the vacuum energy $\epsilon_{\rm vac}$ in Eq.(\ref{Compensation}). But this term in the action does not contribute to the equations of motion being a total derivative in the same way as the action (\ref{4volume}) for the v-brane. 
Another similarity between the two actions concerns the $T_4$ charge of the v-brane, which is also of the order of the vacuum energy density, $T_4 \sim M^4_{\rm Planck} \sim \epsilon_{\rm vac}$, see Eq.(\ref{Tension}). This points to a close connection between v-branes and the 4-form field strength that appears in the Hawking theory and in the $q$-theory based on the Hawking 4-form. This connection can also provide a physical meaning to the 4-form field introduced by Hawking as an element of the v-brane physics.

 \section{Conclusion}
 \label{ConclusionSec}

It appears that there is a close connection between several different directions in physics. These are the pre-geometry developed by Akama, Diakonov and Wetterich, the Rasetti-Regge vortex dynamics and the Hawking theory of the vacuum energy and cosmological constant. In all three cases there are important contributions to the action that are expressed in terms of the differential forms without metric and tetrads. This suggests the possibility of the string theory in a different background, where the metric still does not exist and the action contains only the pre-geometric differential forms including the Novikov-Wess-Zumino term. In our case this is the v-brane, which represents  the 4D extension of the Rasetti-Regge vortex dynamics. The suggested Novikov-Wess-Zumino action in the dynamics of the v-brane  can be 
the part of the general approach to the D-branes.\cite{Myers2002}

 The  v-brane has also the close connection with the Hawking 4-form field strength, and thus can actually justify the introduction of the Hawking field for the description of the vacuum energy,\cite{Hawking1984} which leads to the natural nullification of the cosmological constant in the equilibrium Minkowski vacuum.\cite{KlinkhamerVolovik2008b}

{\it ACKNOWLEDGMENTS}

I thank Oleg Andreev, Alexander Belavin and Yury Obukhov for correspondence.

\end{document}